\documentclass[conference]{IEEEtran}
\IEEEoverridecommandlockouts
\usepackage{cite}
\usepackage{amsmath,amssymb,amsfonts}
\usepackage{algorithmic}
\usepackage{graphicx}
\usepackage{textcomp}
\usepackage{xcolor}
\usepackage{graphicx}
\usepackage{blindtext}
\usepackage{enumitem}
\usepackage{calc}
\usepackage{eso-pic}
\usepackage{pdfpages}
\usepackage{amsmath,amssymb}
\usepackage{subfigure}
\makeatletter
\usepackage[pagestyles]{titlesec}
\usepackage{enumitem}
\usepackage{fancyhdr}
\usepackage{multirow}
\usepackage[table,xcdraw]{xcolor}
\usepackage{colortbl}
\usepackage{float}
\usepackage{subfloat}
\usepackage{subcaption}
\usepackage{stfloats}
\usepackage{microtype}
\usepackage{booktabs}
\usepackage{comment}

\def\BibTeX{{\rm B\kern-.05em{\sc i\kern-.025em b}\kern-.08em
    T\kern-.1667em\lower.7ex\hbox{E}\kern-.125emX}}
\begin{document}

\title{\texttt{CRAMER}: Low-power CNN-based Hardware Design for Real-time EMG-based Hand Gesture Recognition\\

}

\author{
\IEEEauthorblockN{
Kamal Sai Malla,
Pradhuman Singh,
Madhuri Nissankararao,
Swarnima,
Debayan Das
}
\IEEEauthorblockA{
\textit{Department of Electronic Systems Engineering}, Indian Institute of Science, Bengaluru, India \\
\{kamalmalla, debayandas\}@iisc.ac.in
}
}

\maketitle
\thispagestyle{plain}
\pagestyle{plain}

\begin{abstract}
This work presents \texttt{CRAMER}, an energy-efficient Convolutional Neural Network (CNN)-based hardware accelerator for real-time hand gesture recognition using multi-channel sEMG signals on wearable edge devices. The proposed streaming 1D CNN architecture is optimized for low-power and resource-constrained environments. Implemented in TSMC 65nm technology, the accelerator achieves 95.49\% classification accuracy while supporting scalable operation across different frequency ranges for energy-efficient deployment. Post-synthesis results demonstrate low-latency operation with milliwatt-level power consumption, enabling up to 542.82 hours of continuous operation on a 300\,mAh battery. Compared with existing approaches, \texttt{CRAMER} provides a balanced trade-off between accuracy, latency, and energy efficiency, outperforming Spiking Neural Network(SNN) based designs and achieving comparable accuracy to Quantized Depthwise Separable Convolutional Neural Network (QDS-CNN) architectures with significantly lower power consumption.
\end{abstract}

\vspace{1mm}
\vspace{-4pt}
\section{Introduction}
The rapid growth of wearable technologies such as smartwatches and fitness bands has driven the need for systems capable of continuous physiological monitoring. In this context, EMG-based hand gesture recognition has emerged as an effective approach for enabling intuitive human--machine interaction. Surface EMG (sEMG) captures muscle activity, providing a direct interface for applications including AR/VR control, prosthetic devices, and wearable electronics. In this paper, we present \texttt{CRAMER}, a CNN-based hardware accelerator for real-time gesture recognition using multi-channel EMG signals. The system performs low-latency inference on an energy-efficient ASIC using fixed-point arithmetic, with the model trained offline to classify six gesture classes. To improve efficiency, Principal Component Analysis (PCA) is used to reduce input dimensionality while preserving accuracy. Combined with a streaming CNN architecture, this approach minimizes memory access and enhances hardware utilization. The proposed design achieves over 95\% accuracy with low latency and power, making it suitable for wearable edge applications.
\begin{figure*}[t]
    \centering
    \includegraphics[width=1\linewidth]{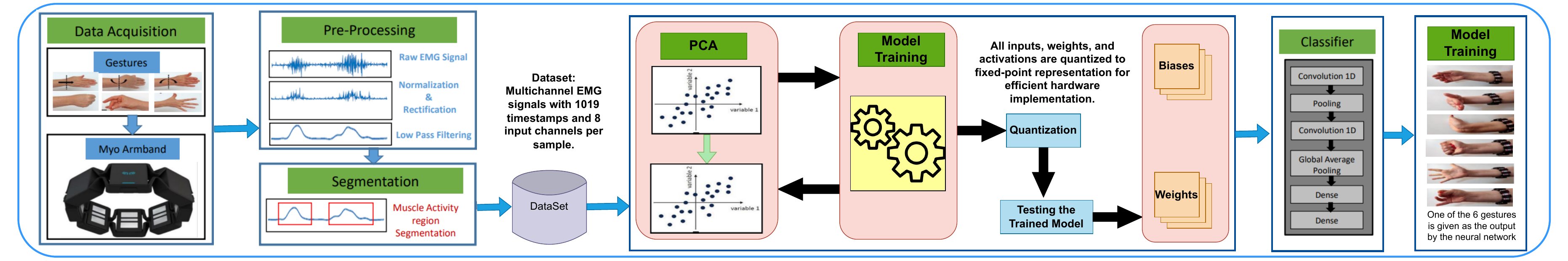}
    \caption{Block-level representation of the \texttt{CRAMER} workflow for EMG-based gesture recognition, illustrating signal acquisition via a Myo armband, preprocessing and segmentation of EMG signals, dimensionality reduction using PCA, offline CNN training and quantization, followed by real-time inference on hardware for gesture classification.}
    \label{Overview}
\end{figure*}
\subsection{Motivation}
Recent advancements in wearable and edge computing systems have increased the demand for natural human-machine interaction. Gesture recognition plays a key role in applications such as wearable electronics, AR/VR, and IoT platforms, but edge deployment imposes strict constraints on latency, computational efficiency, and power consumption. Wearable devices operate under limited battery capacity and compact form factors, requiring highly optimized architectures that balance performance and energy efficiency. From a hardware perspective, GPUs offer high performance but are power-intensive, making them unsuitable for edge environments. FPGAs offer flexibility but incur overhead from programmable interconnects, reducing efficiency. In contrast, ASICs enable customized designs with lower power, reduced latency, and compact implementation, though they require close algorithm--hardware co-design. EMG-based gesture recognition provides a robust, non-visual interface by capturing muscle activity, making it independent of environmental conditions. This approach supports health monitoring and rehabilitation using muscle activity tracking, assistive and prosthetic devices for precise user-intent control, and interactive AR/VR and consumer applications with low-latency gesture input.\\
These factors motivate the development of energy-efficient hardware accelerators for real-time EMG-based gesture recognition with high accuracy and low power consumption.
\subsection{Contribution}
The key contributions of this work are as follows:
\begin{itemize}
    \item Proposed a PCA-CNN-based 1D streaming EMG gesture recognition energy-efficient accelerator, achieving 95.49\% accuracy with improved efficiency.
    \item Designed and implemented the \texttt{CRAMER} accelerator for real-time multi-channel EMG processing using a streaming CNN architecture.
    \item Achieved energy-efficient operation with low power consumption ($\sim2 mW$ at 1.99 MHz) while maintaining real-time performance ($\sim4.5 ms$ at 1.99 MHz), enabling long-duration ($\sim 433$ inferences per charge) wearable use.
\end{itemize}

\subsection{Paper Organization}
The remainder of the paper is organized as follows. Section II reviews the background and related work on hand gesture recognition systems. Section III presents the EMG classifier design and the training of the \texttt{CRAMER} model based on PCA-CNN. Section IV describes the hardware implementation of the \texttt{CRAMER} architecture. Section V presents the implementation results and performance evaluation. Finally, Section VI concludes the paper.

\section{Background and Related Work}
Gesture recognition has been widely studied across multiple sensing modalities. Vision-based approaches use image and video data to extract motion, shape, and color features, achieving high accuracy but remaining sensitive to lighting and occlusion. In contrast, sensor-based techniques such as Inertial Measurement Units (IMUs) and surface electromyography (sEMG) provide a more robust solution by directly capturing motion and muscle activity. sEMG-based systems effectively represent user intent in real time, making them suitable for applications such as rehabilitation and prosthetic control~\cite{Mongardi2022}. Deep learning has significantly improved gesture recognition performance. Convolutional Neural Networks (CNNs) learn hierarchical features from raw signals, while Recurrent Neural Networks (RNNs) capture temporal dependencies. Reinforcement learning approaches such as Deep Q-Networks (DQNs) have also been explored for adaptive systems~\cite{Jiang2020}. Recent work focuses on deploying sEMG models on resource-constrained platforms such as FPGAs and microcontrollers~\cite{Cruz2023}, as well as on hybrid EMG-IMU systems to improve robustness~\cite{MEGURU2020}. From a hardware perspective, dedicated accelerators improve energy efficiency and latency for wearable devices, but existing solutions often face challenges such as high computational complexity, inefficient utilization, and limited generalization. These challenges motivate the need for efficient, hardware-aware architectures. In this work, we propose an EMG-based classification framework with improved feature representation and a hardware-optimized CNN design.

\section{EMG Classifier Design and Model Training}
\begin{figure}[t]
\centering
\setlength{\abovecaptionskip}{2pt}
\setlength{\belowcaptionskip}{-6pt}
\includegraphics[width=1\linewidth]{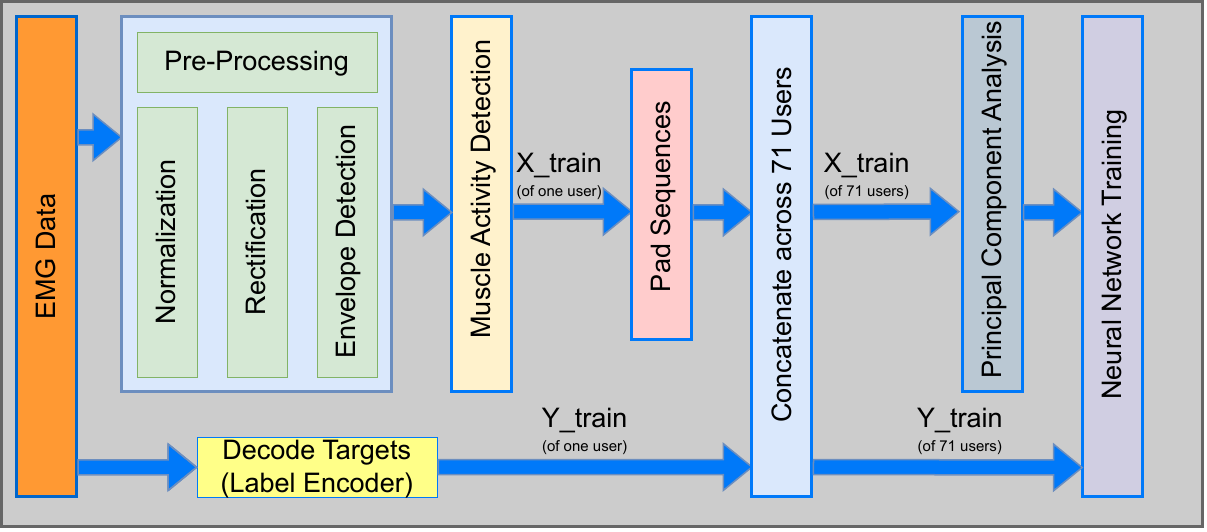}
\caption{Overview of the EMG gesture recognition training pipeline, illustrating preprocessing, activity segmentation, PCA-based feature reduction, and CNN training.}
\label{Training}
\end{figure}

The proposed gesture recognition framework is developed using the EMG-EPN-612 dataset~\cite{Romero2022}, which contains multi-channel surface electromyography (sEMG) recordings from multiple users performing six hand gestures. The dataset provides sufficient inter-user variability for evaluating model generalization across subjects. To identify a suitable architecture, two approaches are explored: a DTW-CNN model and a PCA-CNN model. The DTW-CNN relies on temporally aligned single-channel features, while the PCA-CNN operates on multi-channel EMG inputs after dimensionality reduction. A comparative evaluation (Table~\ref{tab:my-table}) shows that DTW-CNN achieves 81.36\% accuracy, whereas PCA-CNN significantly improves performance to 95.49\%. Based on this improvement, the PCA-CNN architecture is selected for implementation in the proposed \texttt{CRAMER} accelerator due to its superior feature representation and hardware scalability.

\subsection{Signal Preprocessing}
As shown in Fig.~\ref{Training}, the processing pipeline begins with preprocessing of raw EMG signals. The acquired signals are normalized to reduce amplitude variations across users and recording conditions. Rectification converts the signals to a unipolar form for simplified processing, while a low-pass Butterworth filter extracts the signal envelope by suppressing high-frequency noise and preserving muscle activation information.

\subsection{Activity Segmentation}
Following preprocessing, the system identifies segments corresponding to active muscle contractions. This is achieved by combining the processed signals from the six PCA-reduced channels into a unified representation that captures overall muscle activity. Spectrogram-based analysis is then employed to detect regions of significant activity. Only these segments are retained for further processing, reducing redundant computation and improving model efficiency.

\subsection{Feature Extraction using PCA}

To reduce data dimensionality and improve computational efficiency, Principal Component Analysis (PCA) is applied to the segmented EMG signals. PCA transforms the input data into a set of orthogonal components that capture the most significant variations in the signal. This transformation results in compact feature vectors that retain essential information while minimizing redundancy. The reduced feature representation is particularly beneficial for hardware implementation, as it decreases memory requirements and data movement overhead.

\subsection{CNN Model Architecture and Training}

The proposed \texttt{CRAMER} model processes input EMG data represented as
\[
X \in \mathbb{R}^{1019 \times 6},
\]
where 1019 corresponds to the temporal dimension and 6 represents the PCA-reduced effective EMG channels derived from the original 8-channel acquisition. The network architecture consists of two one-dimensional convolutional (Conv1D) layers designed to extract temporal features from the input signals. These layers are followed by a max pooling stage that reduces temporal resolution while preserving salient features. A global average pooling layer is then used to aggregate feature maps into a compact representation. The resulting feature vector is passed through two fully connected layers consisting of 64 and 6 neurons, respectively. The final layer produces class scores corresponding to the six gesture categories. All model parameters are quantized and represented using fixed-point arithmetic to enable efficient hardware implementation without significant loss in accuracy.

\subsection{Training and Evaluation}

The model is trained using data collected from 71 users, with each user contributing 150 samples. To evaluate generalization performance, the trained model is tested on data from 71 users.
\begin{figure}[t]
\centering
\setlength{\abovecaptionskip}{2pt}
\setlength{\belowcaptionskip}{-6pt}
\includegraphics[width=1\linewidth]{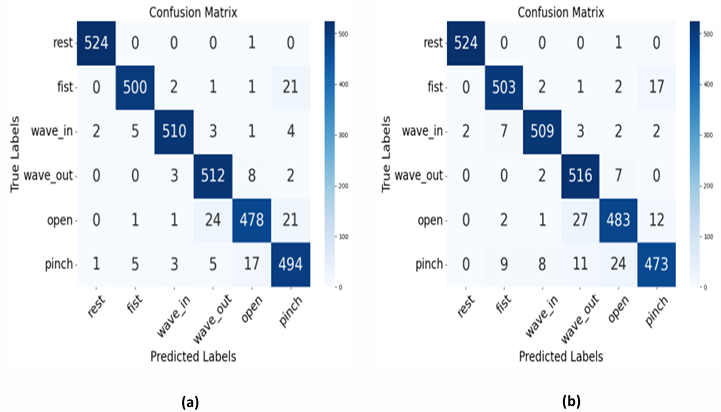}
\caption{Confusion matrices illustrating classification performance of the \texttt{CRAMER} model using (a) floating-point and (b) fixed-point representations.}
\label{Confusion}
\end{figure}
As illustrated in Fig.~\ref{Confusion}, the model achieves an accuracy of 95.80\% when evaluated using floating-point precision. After quantization to fixed-point representation, the accuracy is slightly reduced to 95.49\%, indicating minimal degradation. This demonstrates that the model is well-suited for hardware deployment with fixed-point arithmetic.
\begin{table}[t]
\centering
\caption{Comparison of EMG Classification Models}
\label{tab:my-table}
\small
\renewcommand{\arraystretch}{1.1}
\begin{tabular}{|l|c|c|}
\hline
\textbf{Model} & \textbf{Parameters} & \textbf{Accuracy (\%)} \\
\hline
DTW-CNN Model & 8806 & 81.36 \\
\hline
PCA-CNN Model & 9126 & 95.49 \\
\hline
\end{tabular}
\end{table}
The trained PCA-CNN model is subsequently deployed in the \texttt{CRAMER} hardware accelerator for real-time inference.

\section{Hardware Architecture and Implementation of \texttt{CRAMER}}
\begin{figure}[t]
    \centering
    \includegraphics[width=\linewidth]{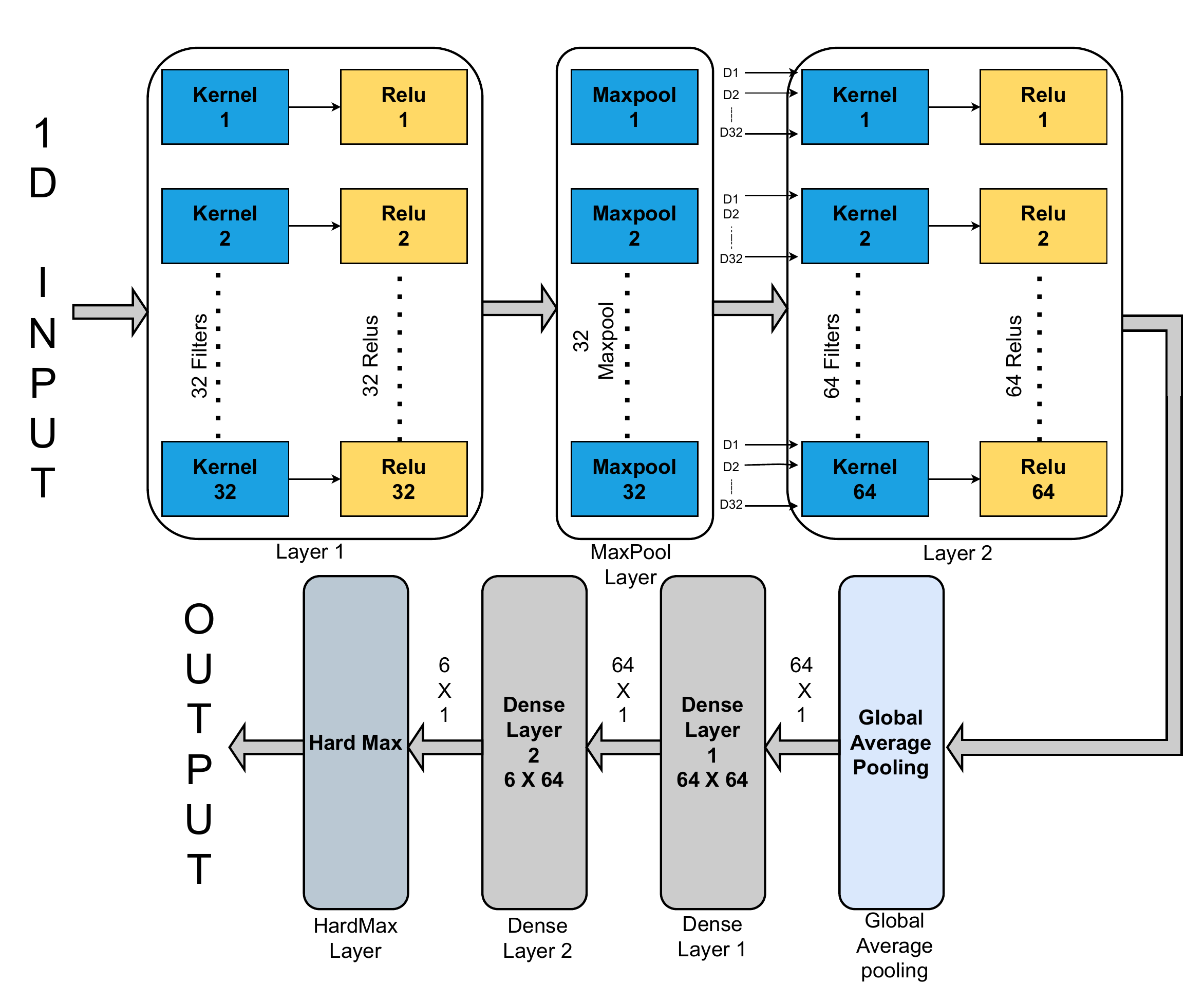}
    \caption{Hardware architecture of the proposed \texttt{CRAMER} accelerator showing convolution, pooling, dense layers, and classification stages.}
    \label{CRAMER Model Hardware}
\end{figure}

\vspace{-2pt}
The hardware realization of the proposed \texttt{CRAMER} framework implements a streaming convolutional neural network for real-time EMG-based gesture recognition. The architecture (Fig.~\ref{CRAMER Model Hardware}) is optimized for low-power operation while maintaining high throughput and low latency. The accelerator processes multi-channel EMG inputs of size $1019 \times 6$, where the temporal dimension corresponds to signal samples and the spatial dimension to EMG channels. The datapath consists of two convolutional stages followed by feature aggregation and fully connected classification layers. During training, a Softmax layer computes class probabilities, whereas in hardware inference, it is replaced by a HardMax unit to select the maximum logit, improving efficiency.
\subsection{Streaming Dataflow and Input Representation}
The input EMG signal is modeled as: $X \in \mathbb{R}^{1019 \times 6}$ where each row corresponds to a temporal sample and each column corresponds to an EMG channel. To reduce memory overhead, the architecture uses a streaming dataflow model, where input samples are processed sequentially. This eliminates the need for storing large intermediate buffers and significantly reduces memory access energy.
\subsection{Convolutional Feature Extraction}
\subsubsection{First Convolution Stage}
\begin{figure}[t]
    \centering
    \includegraphics[width=\linewidth]{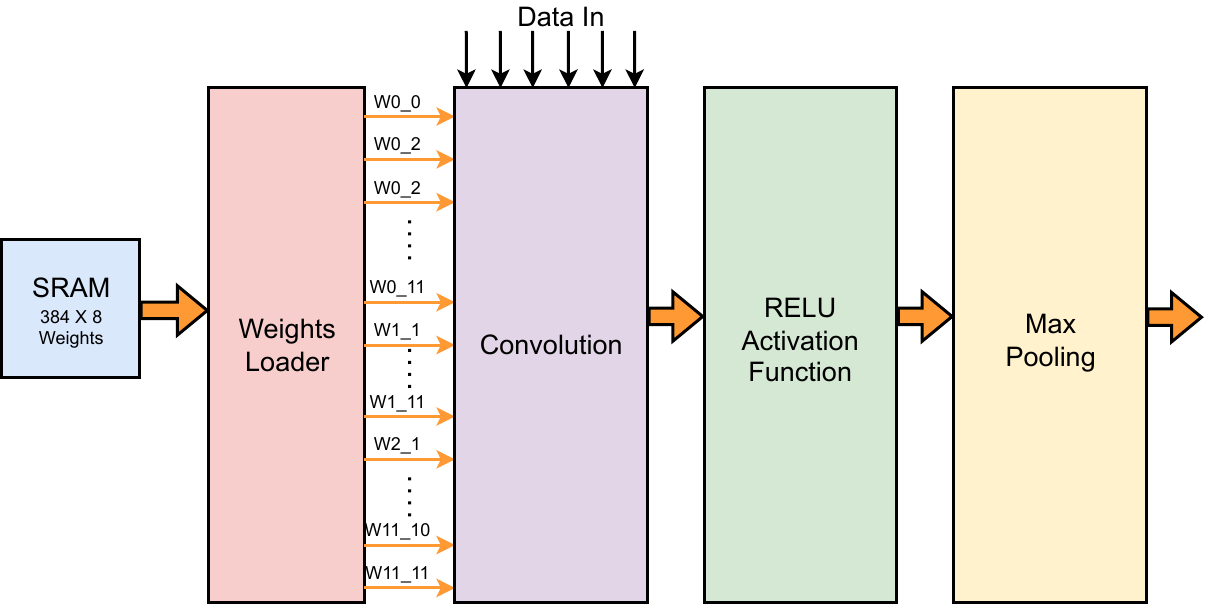}
    \caption{First convolution stage extracting local temporal features from EMG signals}
    \label{Layer 1}
\end{figure}

\begin{figure}[t]
    \centering
    \includegraphics[width=\linewidth]{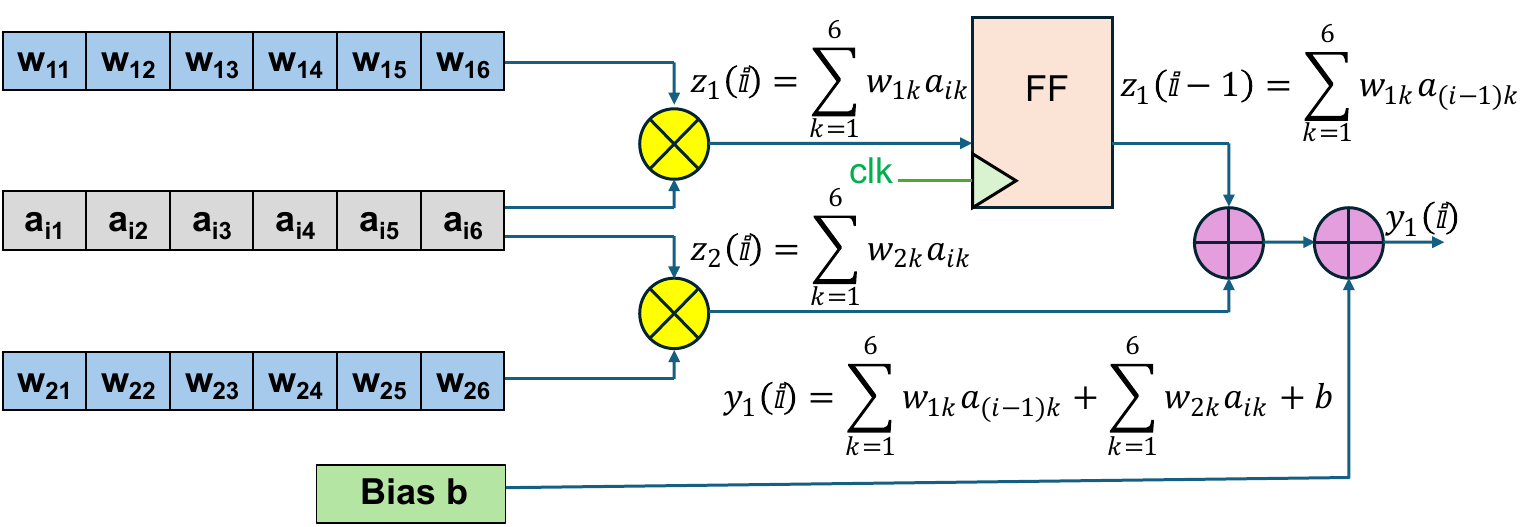}
    \caption{Filter structure for Layer 1 illustrating multi-channel temporal convolution}
    \label{Layer 1 Filter}
\end{figure}

The first convolutional layer extracts local temporal correlations across all EMG channels. As shown in Fig.~\ref{Layer 1}, the layer applies 32 filters, each of size $2 \times 6$.
For each filter $k$, the output at time index $t$ is computed as:
\[
y_t^{(k)} = \sum_{i=0}^{1} \sum_{j=0}^{5} x_{t+i,j} \cdot w^{(k)}_{i,j} + b^{(k)}
\]
Each filter contains $2 \times 6 = 12$ weights, resulting in a total of $384$ weights across all filters, along with 32 bias values. The weights are stored in on-chip SRAM and are sequentially loaded into the convolution engine. The multiply–accumulate (MAC) unit processes the data in a pipelined manner to maximize throughput.\\
The output feature map has dimensions $32 \times 1018$. The corresponding filter structure is depicted in Fig.~\ref{Layer 1 Filter}.

\vspace{6pt}
\subsubsection{Second Convolution Stage}
\begin{figure}[t]
    \centering
    \includegraphics[width=1\linewidth]{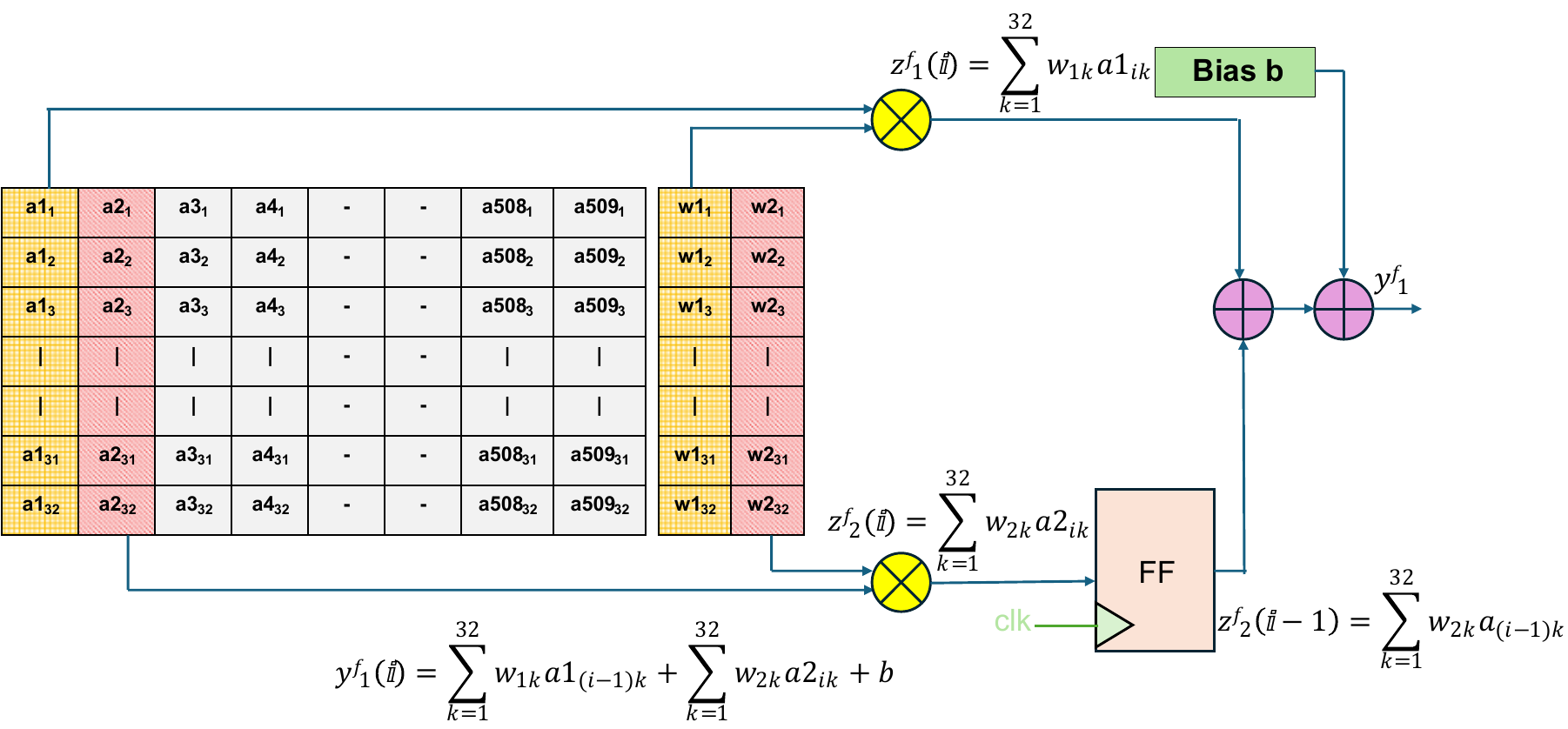}
    \caption{Filter structure for Layer 2 demonstrating higher-order feature extraction}
    \label{Layer 2 Filter}
\end{figure}

The second convolutional layer captures higher-level temporal dependencies by combining features from the previous stage. The input to this layer has dimensions $32 \times 509$ after pooling.
\begin{figure}[t]
    \centering
    \includegraphics[width=1\linewidth]{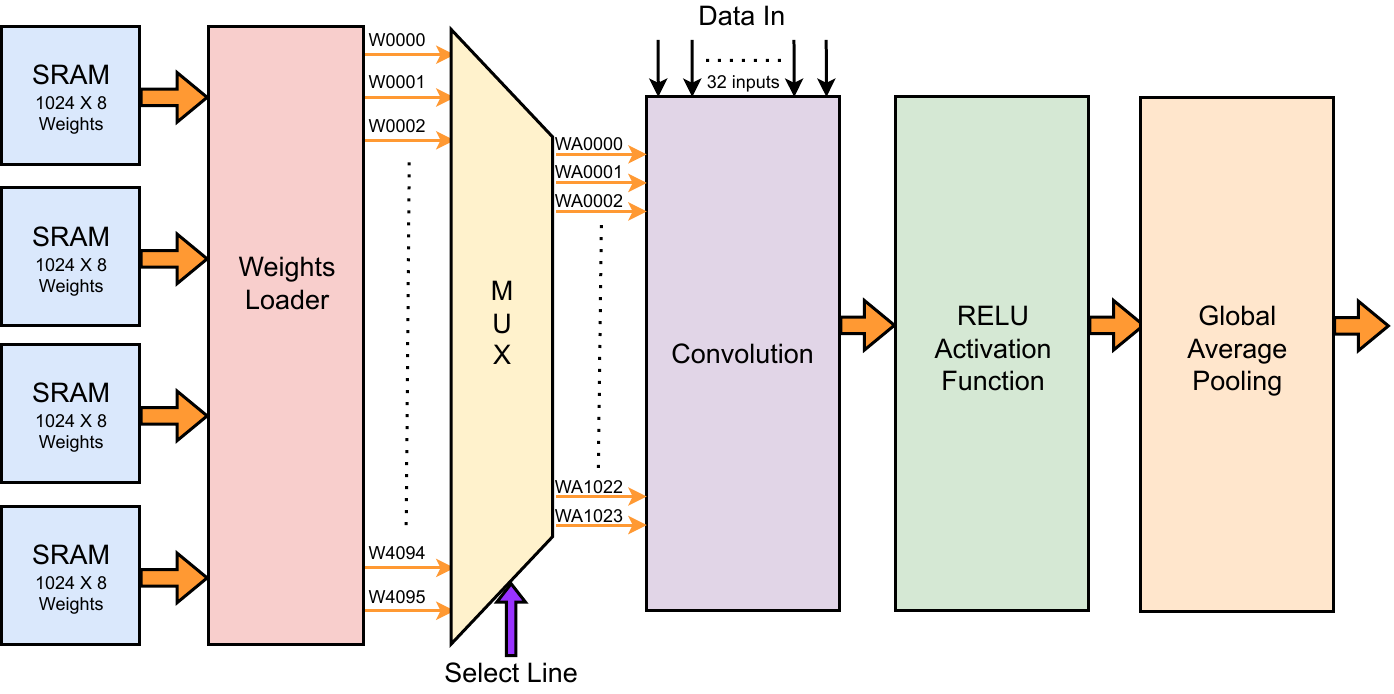}
    \caption{Second convolution stage combining intermediate features}
    \label{Layer 2}
\end{figure}
This layer employs 64 filters of size $2 \times 32$. The convolution operation is expressed as:
\[
y_t^{(k)} = \sum_{i=0}^{1} \sum_{j=0}^{31} x_{t+i,j} \cdot w^{(k)}_{i,j} + b^{(k)}
\]
Each filter contains 64 weights, resulting in a total of $4096$ weights and 64 biases. To minimize hardware cost, the architecture avoids instantiating 64 parallel convolution units. Instead, filters are partitioned into groups, and a shared computation engine is reused across cycles. A multiplexer selects the active filter group, enabling efficient hardware utilization.\\
The output feature map size is $64 \times 508$. The detailed filter implementation is shown in Fig.~\ref{Layer 2 Filter}.
\subsection{Non-Linearity: ReLU}
After convolution, the feature maps are passed through a Rectified Linear Unit (ReLU) activation function:$f(x) = \max(0, x)$. This operation eliminates negative values and introduces non-linearity into the model. In hardware, ReLU is implemented using a simple comparator, making it highly efficient.
\subsection{Pooling Operations}
\subsubsection{Max Pooling}
Following the first convolution layer, max pooling is applied with a stride of 2 to reduce the temporal resolution:$m_k(t) = \max(y_k(2t), y_k(2t+1))$. This reduces the feature map size from $1018$ to $509$ while retaining essential features. The operation is implemented using comparator logic and counters to support streaming execution.
\subsubsection{Global Average Pooling}
\begin{figure}[t]
    \centering
    \includegraphics[width=1\linewidth]{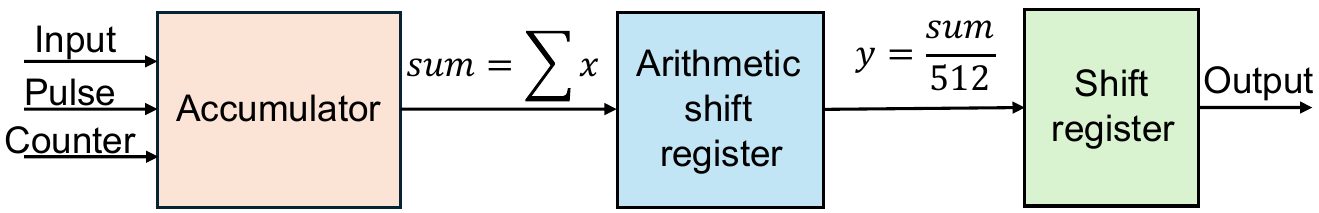}
    \caption{Global average pooling architecture for feature compression}
    \label{GAP}
\end{figure}

The final convolution output is processed using Global Average Pooling (GAP), as shown in Fig.~\ref{GAP}.
For each feature map $f$, the output is computed as:
\[
q_f \approx \frac{1}{512} \sum_{t=1}^{508} y_{f,t}
\]
This results in a compact feature vector of size $64 \times 1$. The division is approximated using a right-shift operation, significantly reducing hardware complexity.
\subsection{Fully Connected Layers}
\subsubsection{Dense Layer 1}
The first dense layer transforms the 64-dimensional feature vector into a higher-level representation:
\[
z = W_1 q + b_1
\]
Each neuron computes:
\[
z_j = \sum_{k=0}^{63} q_k w_{j,k} + b_j
\]
To improve throughput, the architecture employs four parallel processing blocks, each computing 16 outputs simultaneously. The weights are stored in SRAM banks, and data is distributed through a selector network.
\begin{figure}[t]
    \centering
    \includegraphics[width=1\linewidth]{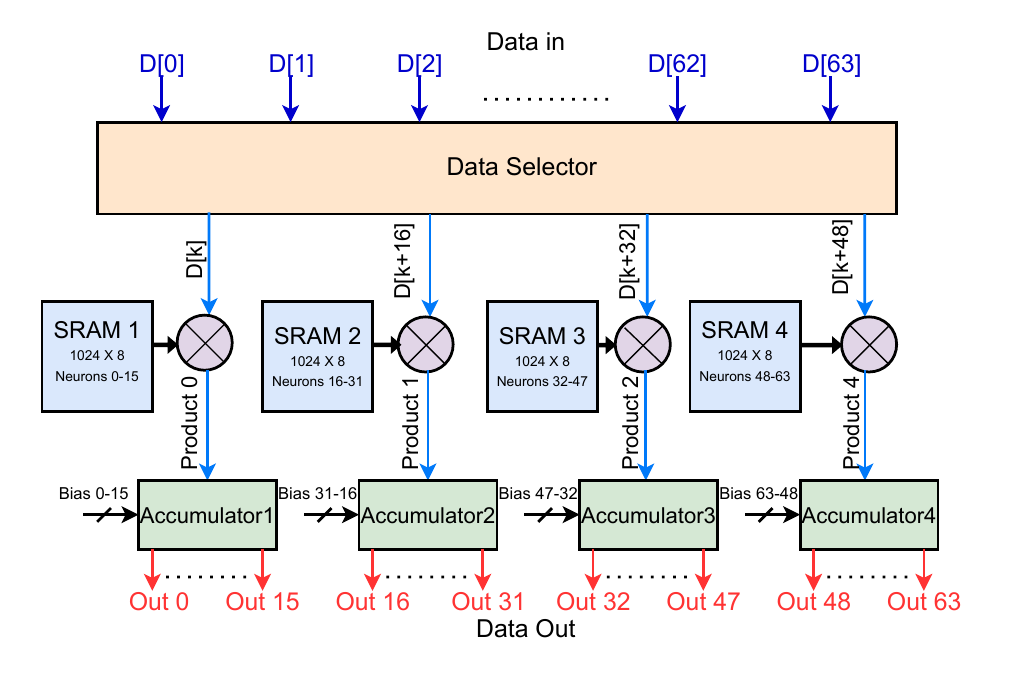}
    \caption{Parallel architecture for Dense Layer 1}
    \label{Dense 1}
\end{figure}
\subsubsection{Dense Layer 2}
The second dense layer maps the intermediate representation to six output logits:
\[s_i = \sum_{k=0}^{63} q_k w_{i,k} + b_i\]
Since only six outputs are required, a single MAC unit is reused sequentially, reducing area and power consumption.
\subsection{HardMax Classification}
To simplify inference, the Softmax function used during training is replaced with a HardMax operation:
\[\hat{y} = \arg\max_{i \in \{0,\dots,5\}} s_i\]
This operation selects the class with the highest score and is implemented using a comparator tree, eliminating the need for exponentiation and division.
\section{Implementation Results}
\subsection{Inferences per charge and Latency}
\begin{figure}[t]
    \centering
    \includegraphics[width=1\linewidth]{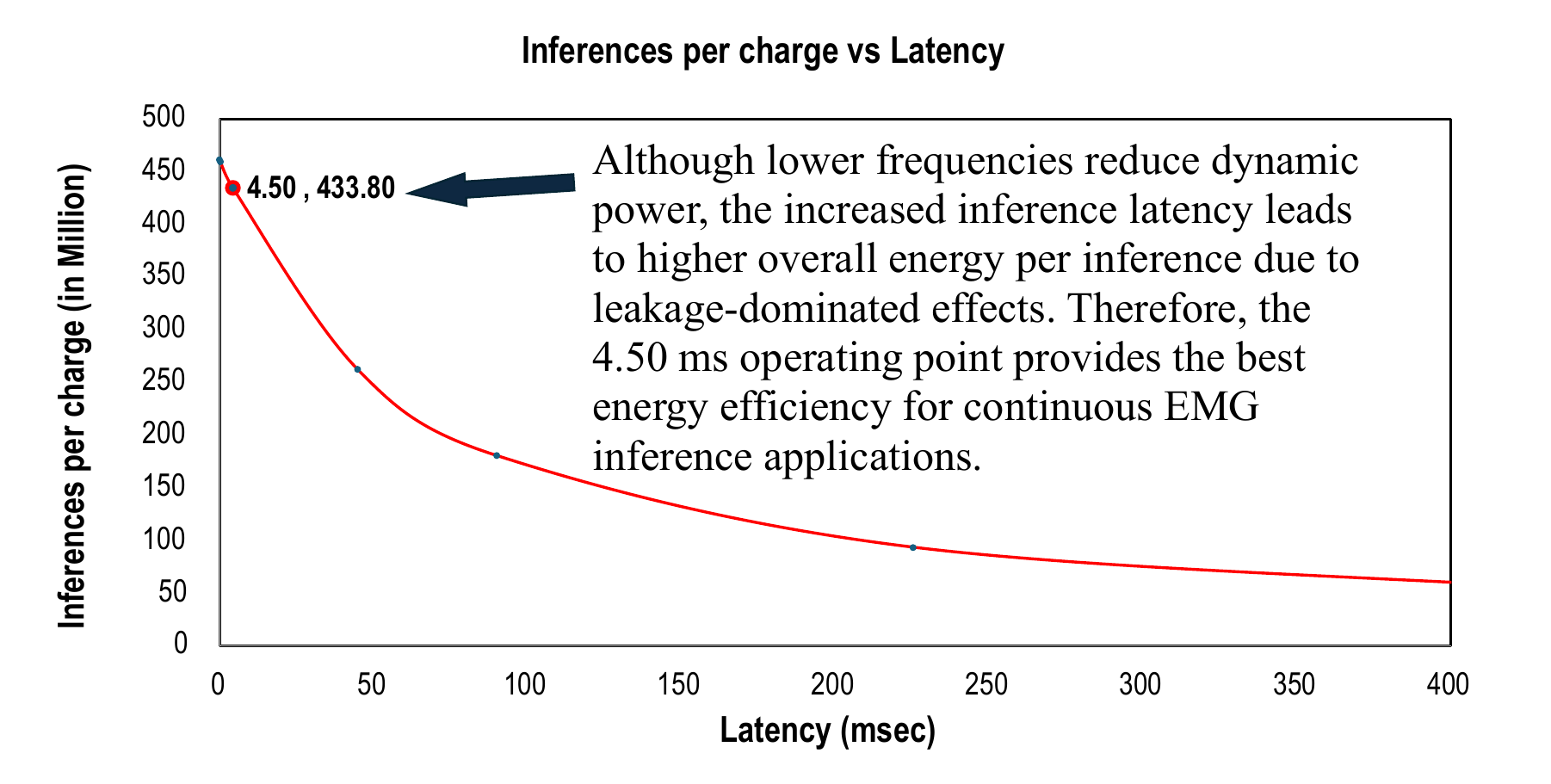}
    \caption{Number of EMG samples inferred per battery charge versus post-synthesis inference latency, showing the optimal energy-efficient operating point at a latency of 4.50\,ms.}
    \label{Inference}
\end{figure}

Figure~\ref{Inference} illustrates the relationship between inference latency and the number of EMG samples processed per battery charge. Lower operating frequencies reduce dynamic power consumption, but excessive reduction increases inference latency and leakage dominated energy overhead.
The optimal operating point occurs at frequency of 1.992 MHz with a post-synthesis inference latency of 4.504\,ms as shown in Table \ref{tab:performance} , enabling approximately $4.34 \times 10^2$ million inferences on a 300\,mAh battery charge with each inference of 9.21$\mu$J. Beyond this point, the number of inferred samples decreases due to increased leakage energy reduces the number of inferences per charge. Therefore, the 4.504\,ms operating point provides the best tradeoff between latency and energy efficiency for continuous wearable EMG inference applications.
\begin{table}[t]
\centering
\caption{Performance, power, energy, and battery lifetime of \texttt{CRAMER} at different operating frequencies}
\label{tab:performance}
\small
\renewcommand{\arraystretch}{1.1}

\begin{tabular}{|c|c|c|c|c|c|}
\hline
\textbf{Freq} & \textbf{Latency} & \textbf{Power} & \textbf{Energy} & \textbf{Runtime} & \textbf{Inferences} \\
\textbf{} & \textbf{} & \textbf{} & \textbf{} & \textbf{} & \textbf{per charge} \\
\textbf{(MHz)} & \textbf{($\mu$s)} & \textbf{(mW)} & \textbf{($\mu$J)} & \textbf{(hr)} & \textbf{(Million)} \\
\hline

76.85 & 90.08 & 96.20 & 8.667 & 11.54 & 461\\
\hline
19.29 & 450.40 & 19.35 & 8.713 & 57.37 & 458\\
\hline
\textbf{1.99} & \textbf{4504} & \textbf{2.045} & \textbf{9.210} & \textbf{542.82} & \textbf{433}\\
\hline
0.199 & 45040 & 0.339 & 15.268 & 3274.46 & 261\\
\hline
0.099 & 90080 & 0.246 & 22.159 & 4512.00 & 180\\
\hline
0.024 & 225200 & 0.190 & 42.788 & 5842.10 & 93\\
\hline
0.0199 & 450400 & 0.171 & 77.081 & 6491.23 & 51\\
\hline

\end{tabular}
\end{table}

\subsection{Power Distribution Analysis}
To analyze the energy characteristics of the proposed accelerator, a power breakdown is performed at the energy-efficient operating point of 1.992MHz, where total power consumption is 2.045mW and energy 9.21$\mu$J. The distribution of power components is summarized in Table~\ref{PowerComponents}. Internal power accounts for 85.36\% of total consumption, indicating that most energy is spent on arithmetic operations such as convolution, accumulation, and activation. Switching and leakage power contribute 7.25\% and 7.39\%, respectively. The relatively low switching power indicates reduced interconnect activity and efficient dataflow with minimal unnecessary transitions. Overall, this power distribution highlights a compute-dominated architecture, where energy is primarily utilized for useful computation rather than data movement or idle dissipation. These characteristics support energy-efficient operation for long-duration wearable applications.
\begin{table}[t]
\centering
\caption{Power component breakdown at the energy-efficient operating point (1.992 MHz)}
\begin{tabular}{|c|c|c|}
\hline
\textbf{Power Component} & \textbf{Power (mW)} & \textbf{Percentage} \\ \hline
Internal Power & 1.746 & 85.36\% \\ \hline
Switching Power & 0.148 & 7.25\% \\ \hline
Leakage Power & 0.151 & 7.39\% \\ \hline
Total Power & 2.045 & 100\% \\ \hline
\end{tabular}
\label{PowerComponents}
\end{table}

\subsection{Comparison with FPGA-Based EMG Accelerators}
A comparison with existing EMG-based gesture recognition accelerators is presented in Table~\ref{FPGAComparison}, considering model complexity, accuracy, latency, and power.\\
The QDS-CNN model in~\cite{Guo2024} uses approximately 5000 parameters and achieves 94.92\% accuracy, whereas the proposed PCA-CNN employs 9126 parameters and achieves higher accuracy (95.49\%), indicating improved feature representation. The SNN approach in~\cite{Mehrabi2026} achieves only 76\% accuracy, highlighting its limited modeling capability.\\
The FPGA-based QDS-CNN operates at 200MHz with 41.9~$\mu$s latency but consumes 317mW, while the SNN approach offers low latency but at the cost of competitive accuracy. In contrast, the proposed \texttt{CRAMER} ASIC in TSMC 65nm achieves significantly lower power, ranging from 96.20mW to 2.045mW at different frequencies. At the energy-efficient operating point, it achieves real-time performance at 2.045mW with 4.5ms latency, which remains acceptable for gesture recognition. Overall, ASIC model of \texttt{CRAMER} demonstrates a superior trade-off between accuracy, latency, and energy efficiency, making it suitable for continuous wearable applications.
\begin{table}[t]
\centering
\normalsize
\caption{Comparison of \texttt{CRAMER} with FPGA-based EMG gesture recognition accelerators}
\label{FPGAComparison}

\resizebox{\columnwidth}{!}{
\begin{tabular}{|c|c|c|c|c|c|c|}
\hline

\textbf{Model} &
\textbf{Platform} &
\textbf{\begin{tabular}[c]{@{}c@{}}Clock\\Frequency\\(MHz)\end{tabular}} &
\textbf{\begin{tabular}[c]{@{}c@{}}Accuracy\\(\%)\end{tabular}} &
\textbf{\begin{tabular}[c]{@{}c@{}}Inference\\Time\end{tabular}} &
\textbf{\begin{tabular}[c]{@{}c@{}}Power\\(mW)\end{tabular}} &
\textbf{\begin{tabular}[c]{@{}c@{}}Parameters\end{tabular}} \\

\hline

\begin{tabular}[c]{@{}c@{}}QDS-CNN\\{[}5{]}\end{tabular} &
\begin{tabular}[c]{@{}c@{}}Zynq\\FPGA\end{tabular} &
200 &
94.92 &
41.9$\mu$s &
317 &
5000 \\

\hline

\begin{tabular}[c]{@{}c@{}}SNN\\{[}7{]}\end{tabular} &
\begin{tabular}[c]{@{}c@{}}Cyclone V\\FPGA\end{tabular} &
2.4 &
76 &
1.2 ms &
NA &
NA \\

\hline

\multirow{2}{*}{CRAMER} &
\begin{tabular}[c]{@{}c@{}}Zynq\\UltraScale+\\FPGA\end{tabular} &
76 &
\multirow{2}{*}{95.49} &
84.72$\mu$s &
519 &
\multirow{2}{*}{9126} \\ \cline{2-3}\cline{5-6}

&
\begin{tabular}[c]{@{}c@{}}ASIC\\TSMC 65nm\end{tabular} &
\begin{tabular}[c]{@{}c@{}}1.992\\to\\ 76.852\end{tabular}  &
&
\begin{tabular}[c]{@{}c@{}}90.08 $\mu$s\\to\\ 4.504 ms\end{tabular}  &
\begin{tabular}[c]{@{}c@{}}96.202 \\to\\ 2.045\end{tabular} &
 \\

\hline

\end{tabular}
}
\end{table}
\section{Conclusion}
In this work, we presented \texttt{CRAMER}, a low-power CNN-based hardware accelerator for real-time EMG-based hand gesture recognition in wearable edge systems. The architecture processes PCA-optimized six-channel EMG inputs derived from an original eight-sensor EMG acquisition setup using a streaming 1D CNN with two convolutional layers, global average pooling, and two fully connected layers, implemented using fixed-point arithmetic for efficient hardware realization. The streaming dataflow minimizes memory access and enables efficient hardware utilization, which is critical for low-power operation in edge devices.\\
The accelerator achieves 95.49\% classification accuracy while maintaining low power and latency. Post-synthesis results in TSMC 65nm show operation at 1.992MHz with 4.504ms latency and 2.045mW power, enabling up to 542.82 hours of continuous operation on a 300mAh battery. The ASIC implementation occupies only \(3.696~\mathrm{mm}^2\) while supporting 9126 parameters and real-time streaming inference across scalable operating frequencies.\\
These results demonstrate that the proposed \texttt{CRAMER} achieves a balance between accuracy, latency, and energy efficiency, making it suitable for real-time EMG gesture recognition in wearable edge applications. The architecture also demonstrates the effectiveness of combining optimized dataflow with lightweight CNN models for practical deployment.

Future work will extend the \texttt{CRAMER} architecture to support force-sensitive gesture recognition by expanding the dataset and increasing the output neurons in the classification layer. Architectural optimizations will also be explored to handle the additional computational complexity while maintaining low-power operation.


\begin{thebibliography}{5}

\bibitem{Mongardi2022}
A. Mongardi \textit{et al.}, 
``Hand Gestures Recognition for Human-Machine Interfaces: A Low-Power Bio-Inspired Armband,'' 
\textit{IEEE Transactions on Biomedical Circuits and Systems}, vol. 16, no. 6, pp. 1348--1365, Dec. 2022, doi: 10.1109/TBCAS.2022.3211424.

\bibitem{Jiang2020}
W. Jiang, X. Ye, R. Chen, F. Su, M. Lin, Y. Ma, Y. Zhu, and S. Huang, 
``Wearable on-device deep learning system for hand gesture recognition based on FPGA accelerator,'' 
\textit{Math. Biosci. Eng.}, vol. 18, no. 1, pp. 132--153, Nov. 2020, doi:10.3934/mbe.2021007.

\bibitem{Cruz2023}
P. J. Cruz, J. P. Vásconez, R. Romero, A. Chico, M. E. Benalcázar, R. Álvarez, L. I. B. López, and A. L. Valdivieso Caraguay, 
``A Deep Q-Network based hand gesture recognition system for control of robotic platforms,'' 
\textit{Sci. Rep.}, vol. 13, 7956, 2023, doi:10.1038/s41598-023-34540-x.

\bibitem{MEGURU2020}
[Authors], 
``A gesture-based robot program builder MEGURU,'' 
\textit{Robotics and Computer-Integrated Manufacturing}, vol. 68, suppl. C, 2020, doi:10.1016/j.rcim.2020.102085.

\bibitem{Guo2024}
Y. Guo, G. Gou, P. Yao, F. Gao, T. Ma, J. Sun, M. Han, J. Cheng, C. Liu, M. Zhao, and N. Xue, 
``FPGA-based Lightweight QDS-CNN System for sEMG Gesture and Force Level Recognition,'' 
\textit{IEEE Trans. Biomed. Circuits Syst.}, vol. 00, no. 00, 2024, doi:10.1109/TBCAS.2024.3364235.

\bibitem{8553126}
M.~E.~Benalc{á}zar, C.~E.~Anchundia, J.~A.~Zea, P.~Zambrano, A.~G.~Jaramillo, and M.~Segura, 
``Real-Time Hand Gesture Recognition Based on Artificial Feed-Forward Neural Networks and EMG,'' 
in \textit{Proc. 2018 26th European Signal Processing Conf. (EUSIPCO)}, 2018, pp. 1492--1496, doi:10.23919/EUSIPCO.2018.8553126.

\bibitem{Mehrabi2026}
A. Mehrabi and G. Gargiulo,
``Hardware-Based Spiking Neural Network for Real-Time Hand Gesture Recognition Using MYO Armband EMG Sensor,''
\textit{IEEE Transactions on Consumer Electronics}, 2026.

\bibitem{Romero2022}
R. Romero \textit{et al.},
``Hand Gesture and Arm Movement Recognition for Multimodal Control of a 3-DOF Helicopter,''
in \textit{Robot Intelligence Technology and Applications 6 (RiTA 2021)}, 
J. Kim \textit{et al.}, Eds., 
Lecture Notes in Networks and Systems, vol. 429, Springer, Cham, 2022, 
doi:10.1007/978-3-030-97672-9\_32.

\end{thebibliography}
\end{document}